\documentclass[draft]{agujournal2019}
\usepackage{url} 
\usepackage{lineno}
\usepackage[inline]{trackchanges} 
\usepackage{soul}
\usepackage{caption}
\usepackage{subcaption}

\usepackage{comment}
\usepackage{amsmath}
\usepackage[none]{hyphenat}

\draftfalse

\journalname{Space Weather}

\begin{document}
\makeatletter
\let\@oddhead\@empty
\let\@evenhead\@empty
\makeatother

%
%


\title{SNOW: A Tool for Mapping the Relative Response of Neutron Monitors to Solar Neutrons}

%
%




\authors{A. Dass\affil{1}\thanks{A. Dass and B. De contributed equally to this work.}, B. De\affil{2}, V. Bindi\affil{1}, C. Consolandi\affil{1}, C. Corti\affil{1,3,4}, N. Nikonov\affil{1}}


\affiliation{1}{Department of Physics and Astronomy, University of Hawaii at Manoa, Honolulu, USA}
\affiliation{2}{Department of Physical Sciences, Indian Institute of Science Education and Research, Kolkata, India}
\affiliation{3}{NASA Goddard Space Flight Center, Greenbelt, USA}
\affiliation{4}{Universities Space Research Association, Washington DC, USA}




\correspondingauthor{Abhinandan Dass}{dassabhi@hawaii.edu}



\begin{keypoints}
\item The tool maps and ranks relative neutron monitor responses to solar neutrons using two response models
\item Both models identify the same highest-ranked station within their common angular coverage for eight historical events
\item The two models predict different relative responses at large solar zenith angles
\end{keypoints}

%
%

%
%


\begin{abstract}
The expected solar neutron signal at ground-based neutron monitors varies with station altitude and solar zenith angle. We have developed SNOW (Solar Neutron Observability Worldmap), a numerical tool that maps the relative response of an NM64 neutron monitor at a reference atmospheric depth and accounts for station altitude when comparing individual monitors. The user specifies the event date and UTC time, assumed source spectral index, and response model. The station list can be extended. The default model combines the assumed solar neutron source spectrum, neutron survival during Sun--Earth propagation, atmospheric transmission, and the NM64 detector yield. The alternative model uses a published 6NM64 yield function derived from atmospheric cascade simulations, tabulated up to a solar zenith angle of $60^\circ$. For the September 7, 2005 solar neutron event, SNOW ranks Mexico City first among the 16 stations considered, consistent with observations. Using the default model, we find that the sea-level signal falls to 1\% of its overhead value at a solar zenith angle of $\sim 47^\circ$. At similar solar zenith angles, Calgary (1123~m) has a modeled signal five times that at Nain (46~m). Both models identify the same highest-ranked station for all eight historical events within their common angular coverage. The dependence of normalized response on spectral index is sensitive to the lower energy limit and response model. SNOW facilitates rapid identification of favorable neutron monitors following solar flares for solar neutron detection and could be integrated into near-real-time space weather monitoring systems.
\end{abstract}

\section*{Plain Language Summary}
Solar flares can generate high-energy neutrons that travel from the Sun to Earth. Some decay on the way to Earth, while others are absorbed or scattered as they pass through the atmosphere. Neutron monitors in different regions of Earth can respond differently to the same event. We have developed SNOW (Solar Neutron Observability Worldmap), a numerical tool that helps researchers identify favorable neutron monitor stations for solar neutron detection. The tool accounts for how high the Sun is above the horizon, neutron atmospheric attenuation, and station altitude. The user can choose between two models of atmospheric neutron transport and detection. The output includes a global map of the relative neutron monitor response and a comparison of individual stations. For the solar neutron event of September 7, 2005, our model identified Mexico City as the most favorable of the 16 stations considered, consistent with observations. For eight historical events, both models identify the same most favorable station among those they can both evaluate. The expected signal decreases as the Sun approaches the horizon, and higher-altitude stations are generally more favorable for detection. The model requires the event date and time and an assumed energy spectrum for generating the response maps.

%
%

%


%
%
%
%

\section{Introduction}
Solar neutrons produced during solar eruptive events can travel from the Sun to Earth and, if they survive radioactive decay and pass through the atmosphere, contribute to the count rate of ground-based neutron monitors \cite{watanabe2003}. However, the expected response depends on several factors, including the neutron energy spectrum, decay during interplanetary propagation, atmospheric attenuation, and the efficiency of the detector \cite{shibata1994,artamonov2016neutron}. For a particular event, the expected response varies across the globe because the solar zenith angle and station altitude determine the atmospheric depth traversed by the neutrons. The sensitivity of individual neutron monitors and its dependence on observing geometry and event time have been investigated by \citeA{usoskin1997world} and \citeA{artamonov2016neutron}. \citeA{belov2009real} developed a real-time solar neutron monitoring tool to predict the geographic distribution of expected neutron monitor count rate enhancements compared to the galactic cosmic ray background. A computational tool that can quickly identify favorable neutron monitor stations during a solar neutron event could be useful in guiding the selection of observational data for analysis.

We present SNOW (Solar Neutron Observability Worldmap), a numerical model to quickly estimate the relative response of NM64 neutron monitors to solar neutrons as a function of event time and geographic location. The tool is used to construct a global response map and ranks individual neutron monitor stations by their expected responses to identify favorable stations for solar neutron detection. The user inputs the event date and time in UTC, an assumed source spectral index, and chooses between two response models. The default model combines the atmospheric transmission of \citeA{shibata1994} with the NM64 yield function of \citeA{clem2000neutron}, while the alternative model uses the 6NM64 yield function of \citeA{artamonov2016neutron}. The aim is to provide a computational framework for studying the geographic dependence of the expected solar neutron response and investigating the influence of different response models on station selection. SNOW will be integrated into the Pacific Space Weather Center for Mission Support (PSWC) at the University of Hawai'i at Manoa, currently under development.

\section{Solar Neutrons: Production, Propagation, and Detection}
\subsection{Solar Neutron Production and Escape}

Magnetic energy can be released when stressed coronal fields reconnect \cite{shibata2011}. Reconnection converts magnetic energy into particle acceleration, plasma heating, and bulk flows, and can be accompanied by solar flares and coronal mass ejections (CMEs). Some of the accelerated ions, such as protons and alpha particles propagate towards the chromosphere and photosphere, where they can interact with ambient nuclei and produce secondary particles, including neutrons.

A schematic proton ($p$)-induced neutron ($n$) producing reaction is $p + A \rightarrow n + X$, where $A$ and $X$ are the target nucleus and all remaining reaction products, respectively. Several other nuclear reaction channels can give rise to neutrons, including spallation and other interactions involving energetic ions. After a neutron is produced, primarily two possibilities exist. Elastic collisions slow down neutrons produced inside the solar atmosphere leading to its capture by ambient hydrogen at near-thermal energies through the reaction $n + p \rightarrow d + \gamma$. The resultant 2.223\,MeV gamma-ray line provides evidence of neutron production in the solar atmosphere \cite{share2011}. In this work, we consider only those neutrons that escape the solar atmosphere toward Earth.

\subsection{Interplanetary Propagation \& Survival}
Once produced and released from the solar atmosphere, a neutron propagates towards Earth, during which it may undergo a beta decay. Therefore, the probability of a neutron surviving this journey must be taken into account when estimating the expected neutron monitor response. The mean lifetime of a free neutron in its rest frame is $\tau_n=879.4\,\mathrm{s}$ \cite{a2020review}. For neutrons traveling at relativistic speeds, the lifetime measured in the Earth's frame is increased by time dilation. Combining this effect with the flight time from the Sun to Earth gives the survival probability as
\begin{equation}
P_{\text{surv}}(E_k) = \exp\left(- \frac{t_\gamma}{\beta(E_k) \gamma(E_k) \tau_n}\right) ,
\end{equation}
where $t_\gamma = \dfrac{L}{c}$ is the Sun-to-Earth travel time of light, while
\begin{equation}
    \beta(E_k) = \sqrt{1 - \frac{1}{\gamma(E_k)^2}},
    \qquad
    \gamma(E_k) = 1 + \frac{E_k}{m_n c^2},
\end{equation}
are the usual relativistic factors corresponding to the neutron kinetic energy $E_k$  (see \ref{app:neutron-survival} for the derivation).

\subsection{Atmospheric Depth}
\label{sec:atm-depth}
\begin{figure}[htbp]
    \centering
    \begin{subfigure}[t]{0.48\textwidth}
        \centering
        \includegraphics[width=\linewidth]{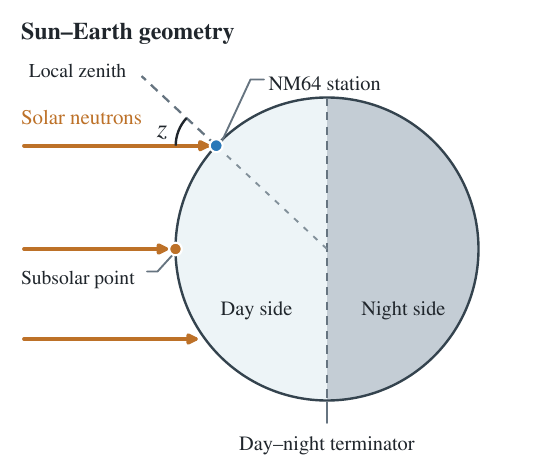}
        \caption{}
        \label{fig:sun_earth_geometry}
    \end{subfigure}
    \hfill
    \begin{subfigure}[t]{0.48\textwidth}
        \centering
        \includegraphics[width=\linewidth]{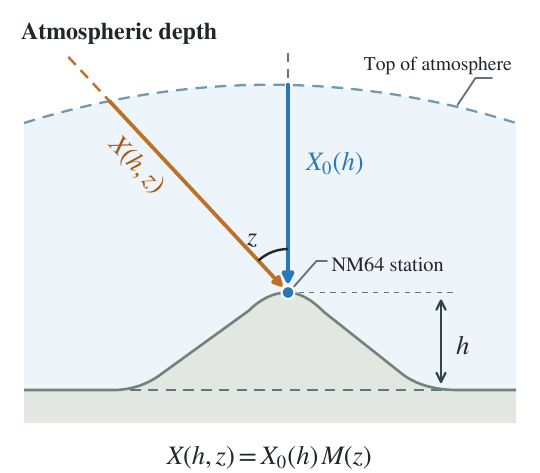}
        \caption{}
        \label{fig:atmospheric_depth}
    \end{subfigure}
    \caption{Illustrative solar neutron observing geometry and atmospheric depth. (a) Solar neutrons travel toward Earth from the Sun. The solar zenith angle $z$ is the angle between the local zenith at the neutron monitor station and the direction toward the Sun. The subsolar point marks where the Sun is directly overhead, and the dashed line is the day--night terminator. (b) The vertical atmospheric depth $X_0(h)$ and slant atmospheric depth $X(h,z)$ for a station at altitude $h$ above sea level. The slant depth and vertical depth are related as $X(h,z)=X_0(h)M(z)$, where $M(z)$ is the adopted relative air-mass approximation.}
    \label{fig:solar_neutron_geometry}
\end{figure}

Neutrons arriving at Earth must pass through the atmosphere before they can be detected. The amount of atmospheric material encountered depends on the altitude of the observation site and the solar zenith angle. The two response models in SNOW account for this dependence differently. In the default model (Section~\ref{sec:default}), the atmospheric transmission is obtained using the slant atmospheric depth and then combined with the NM64 detector response. In the alternative model (Section~\ref{sec:artamonov}), both atmospheric propagation and detector response are incorporated in the 6NM64 yield function of \citeA{artamonov2016neutron}, which depends separately on the vertical atmospheric depth and the solar zenith angle. The solar zenith angle and the corresponding atmospheric paths are illustrated in Figure~\ref{fig:solar_neutron_geometry}.

For a detector at altitude $h$, the vertical atmospheric depth is denoted by $X_0(h)$. For a neutron arriving at zenith angle $z$, the corresponding slant depth is written as
\begin{equation}
X(h,z)=X_0(h)M(z),
\end{equation}
where $M(z)$ is the relative air mass. The curvature-corrected empirical air-mass approximation of \citeA{kasten1989} is used here, and normalized to ensure $M(0^\circ)=1$, so that the slant depth equals the vertical atmospheric depth for a neutron incident vertically:
\begin{equation}
M(z)=
\frac{1+0.50572(96.07995)^{-1.6364}}
{\cos z+0.50572(96.07995-z_{\mathrm{deg}})^{-1.6364}},
\end{equation}
where $z_{\mathrm{deg}}$ denotes the zenith angle in degrees. The vertical atmospheric depth for individual neutron monitor stations is estimated from their respective altitudes employing the standard atmospheric pressure profile. At sea level, the reference pressure is $P_0=1013.25 \mathrm{hPa}$, corresponding to a vertical atmospheric depth of $1033.23 \mathrm{gcm^{-2}}$. Using the atmospheric pressure profile, the altitude dependence of $X_0$ is given by
\begin{equation}
X_0(h) = 1033.23
\left(
1-\frac{0.0065h}{288.15}
\right)^{5.25588}
\mathrm{g\,cm^{-2}},
\end{equation}
where $h$ is the detector altitude in meters. 

The global response maps show how the relative response of a hypothetical NM64 neutron monitor varies with geographic location for a given event date and time. For constructing these maps, we assume a fixed vertical atmospheric depth of $X_{0,\mathrm{ref}}$ at all locations. Unless explicitly specified otherwise by the user, we use $X_{0,\mathrm{ref}}=1030\,\mathrm{g\,cm^{-2}}$ for the default model and $X_{0,\mathrm{ref}}=1000\,\mathrm{g\,cm^{-2}}$ for the alternative model. The latter corresponds to the deepest tabulated value of \citeA{artamonov2016neutron} which they used to represent the sea-level. This helps us to observe the variation in the expected neutron-monitor response due to the solar zenith angle independent of the detector altitude. On the other hand, for individual neutron monitor station responses, their actual altitudes are used to estimate the station-specific atmospheric depths and slant depths. Within each model, we assume a common nominal neutron monitor response, so that the station comparisons reflect differences in observing geometry and atmospheric depth rather than instrument-specific detection sensitivity. In case of the alternative model, we extrapolate the response in vertical atmospheric depth for stations $X_0>1000\,\mathrm{g\,cm^{-2}}$ to standard sea-level depth, as described in a later section~\ref{sec:artamonov}. The difference between the vertical and slant atmospheric depths can be seen in Figure~\ref{fig:solar_neutron_geometry}\subref{fig:atmospheric_depth}.

For both the global maps and the individual neutron monitor stations, we normalize the modeled solar neutron signal to that obtained with the same model for vertically incident neutrons at the reference depth $X_{0,\mathrm{ref}}$. We refer to this ratio as the relative response. The normalization eliminates the arbitrary overall amplitude of the source spectrum helping us to compare relative responses across different geographical locations and detector altitudes. The detailed derivation of the slant depth and the vertical atmospheric depth is given in~\ref{app:atmospheric-depth}.

\section{Numerical Model and NM64 Response}
\subsection{Solar Zenith Angle Calculation Framework in the Model}
For each Solar Neutron Event, the solar zenith angle at the observing neutron monitor is calculated from the event time and the geographic coordinates of the station. The solar zenith angle is required in the determination of atmospheric depth values and subsequent atmospheric attenuation values in the default model, while it is a direct input to the yield function in \citeA{artamonov2016neutron} for the alternative model. The event time is first used to determine the instantaneous geographic position of the Subsolar Point $\left(\phi_{ss}, \lambda_{ss}\right)$. The station coordinates are then used together with the subsolar coordinates to calculate the angular separation between the station's local Zenith and the direction toward the Sun, i.e. the Solar Zenith Angle (Figure~\ref{fig:solar_neutron_geometry}\subref{fig:sun_earth_geometry}).

The subsolar point is the location on Earth's surface at which the Sun is directly overhead at a given instant. Its latitude is equal to the instantaneous solar declination $\left(\delta\right)$, i.e. $\phi_{ss} = \delta$, and its longitude is subsequently calculated from the UTC time of the solar neutron Event and the Equation of Time $(\text{EoT})$ following \citeA{cornwall2003}
\begin{equation}
    \lambda_{ss} = \frac{720-\text{UTC}_{\text{min}}-\text{EoT}}{4} ,
\end{equation}
where $\text{UTC}_{\text{min}}$ is the UTC time in minutes elapsed since midnight and $\text{EoT}$ is expressed in minutes. The resultant longitude is in degrees, with eastward longitudes considered positive, and expressed in the interval $[-180^\circ,180^\circ)$ in the numerical implementation. 

For a given event time, the solar declination and the EoT is calculated using the fractional-year angle $\gamma$ ,
\begin{equation}
    \gamma = \frac{2\pi}{D}\left[N-1+\frac{h-12}{24}\right] ,
\end{equation}
where $N$ is the day of the year and $h$ is the UTC hour, and $D$ is the number of days in the year (366 in leap years, 365 otherwise). The $\text{EoT}$, in minutes, is then evaluated as
\begin{equation}
\begin{aligned}
\text{EoT} = 229.18\big[& 0.000075+0.001868\cos\gamma-0.032077\sin\gamma\\
&-0.014615\cos(2\gamma)-0.040849\sin(2\gamma)
\big] .
\end{aligned}
\end{equation}
The corresponding solar declination is obtained as
\begin{equation}
\begin{aligned}
\delta ={}&
0.006918-0.399912\cos\gamma+0.070257\sin\gamma\\
&-0.006758\cos(2\gamma)+0.000907\sin(2\gamma)\\
&-0.002697\cos(3\gamma)+0.001480\sin(3\gamma) .
\end{aligned}
\end{equation}
The solar declination is in radians and converted to degrees when determining the geographic latitude of the subsolar point. Let the station be located at $(\phi , \lambda)$. The solar zenith angle $z$ is the angle between the local vertical at the station and the direction from the station towards the Sun (Figure~\ref{fig:solar_neutron_geometry}\subref{fig:sun_earth_geometry}). The spherical triangle formed by the North Celestial Pole, the local Zenith, and the Sun gives the Spherical-Law-of-Cosines relation as
\begin{equation}
    \cos z(t) = \sin\phi\sin\phi_{ss}
    + \cos\phi\cos\phi_{ss}\cos H(t) ,
\end{equation}
where $H(t)$ is the Solar Hour Angle with $H(t) = \lambda - \lambda_{ss}$ , and $\phi_{ss} = \delta$. All angular quantities are converted to radians when evaluating the trigonometric functions. A value of $z=0^\circ$ corresponds to the Sun being directly overhead, whereas $z=90^\circ$ corresponds to the Sun lying on the local horizon. Events for which the Sun is below the horizon (i.e. nighttime) correspond to $z>90^\circ$. In our model, the direct solar neutron response is set to zero for $z\geq90^\circ$. The observation geometry is evaluated at the specified UTC time and kept fixed throughout the energy integration. We note that when a reported flare onset time is used, the changes in solar zenith angle during the propagation delay of neutrons relative to photons are neglected.

\subsection{Model Input Data}
The default model requires two energy-dependent input datasets. These are the Atmospheric Transmission Function \cite{shibata1994} and the NM64 Response Function \cite{clem2000neutron}. Since the required numerical values were originally presented graphically or in tabulated form in the corresponding publications, the data are digitized and converted into numerical lookup tables for use in the calculations. Whereas, for the alternative model, we use the tabulated 6NM64 yield function of \citeA{artamonov2016neutron}.

The atmospheric attenuation of solar neutrons is calculated using the transmission function $T(E,X)$. For a neutron incident vertically at the top of the atmosphere (TOA) with kinetic energy $E$, the function gives the mean number of neutrons reaching depth $X$, considering neutrons above 20 MeV including scattered and secondary neutrons. For oblique incidence, we evaluate this function at the slant depth. \citeA{shibata1994} calculated the propagation of solar neutrons through the Earth's atmosphere using a Monte Carlo treatment of nuclear interactions.

The published attenuation curves, from Figure~5 of \cite{shibata1994}, are digitized to construct a two-dimensional lookup table, $T\left(E_i , X_j\right)$ , where $E_i$ denotes the incident neutron kinetic energy and $X_j$ denotes the slant atmospheric depth in $\mathrm{g\,cm^{-2}}$. The lookup table encompasses energies from 50 MeV to 1 GeV, and atmospheric depths from 100 $\mathrm{g\,cm^{-2}}$ to 1400 $\mathrm{g\,cm^{-2}}$. Values from 50--900 MeV and 100--1100 $\mathrm{g\,cm^{-2}}$ are digitized; the 950--1000 MeV rows and the 1200--1400 $\mathrm{g\,cm^{-2}}$ columns are extrapolated. For energies above 1 GeV, the model utilizes the transmission values at 1 GeV for the corresponding atmospheric depth. 

The response of an NM64 neutron monitor to vertically incident neutrons is given in Figure~5 of \citeA{clem2000neutron}, and Figure~8 of \citeA{watanabe2003}. The digitized response $S(E)$ is stored as a two-column lookup table, $\{E_i,S(E_i)\}$, with energies from 10~MeV to 10~GeV. In the default model, we use the same detector response function for all solar zenith angles and account for oblique incidence through the slant atmospheric depth in $T(E,X)$. As an approximation, we evaluate $S(E)$ at the energy of the incident solar neutron at the top of the Earth's atmosphere.

Since the atmospheric transmission and the NM64 response function vary over several orders of magnitude, we interpolate $\log_{10}T$ linearly in slant atmospheric depth $X$ and $\log_{10}E$, and $\log_{10}S$ linearly in $\log_{10}E$. For slant atmospheric depths exceeding $1100\,\mathrm{g\,cm^{-2}}$, we extrapolate $\log_{10}T$ linearly in $X$ at each tabulated energy. The details of the interpolation and extrapolation methods are discussed in~\ref{app:interpolation}.

\subsection{The Source Spectrum}
In the model, we assume a power-law source spectrum in neutron kinetic energy. Power-law descriptions are commonly used for energetic-particle spectra associated with solar flares, including solar neutron events \cite{watanabe2003,watanabe2007highly}. We define $J(E)$ as the relative differential energy spectrum of the solar neutrons escaping the Sun toward Earth. The source spectrum is then written as
\begin{equation}
    J(E) = \left(\frac{E}{E_0}\right)^{-\alpha} ,
\end{equation}
where $E$ is the neutron kinetic energy, $E_0$ is the reference energy, and $\alpha$ is the spectral index. The reference energy was chosen as $E_0 = 1000 \text{ MeV} = 1 \text{ GeV}$. With this choice, $J(E_0) = 1$, so $J(E)$ represents the spectrum relative to its value at 1 GeV. 

\subsection{The Default Response Model}
\label{sec:default}
For a neutron of kinetic energy $E$, the contribution to the modeled signal is determined by four factors: the assumed source spectrum $J(E)$, the probability $P_{\mathrm{surv}}(E)$ that the neutron survives its propagation from the Sun to Earth, the atmospheric transmission $T(E,X)$, and the NM64 response function $S(E)$. We approximate the weighting of the transmitted neutrons by the detector by evaluating $S(E)$ at the kinetic energy of the incident neutron at TOA. The modeled signal at a station located at $(\phi,\lambda)$ and at time $t$ is therefore proportional to
\begin{equation}
R(X) = \int_{E_{\min}}^{E_{\max}} J(E)\,P_{\mathrm{surv}}(E)\, T(E,X)\,S(E)\,dE .
\label{eq:response}
\end{equation}
Here, $X(\phi,\lambda,t)$ is the slant atmospheric depth corresponding to the solar zenith angle at the station at time $t$. Normalizing the modeled signal to that obtained with the Sun directly overhead at the fixed reference atmospheric depth $X_{0,\mathrm{ref}}$, we obtain the dimensionless relative response
\begin{equation}
r(\phi,\lambda,t)= \frac{R(X(\phi,\lambda,t))}
{R(X_{0,\mathrm{ref}})}=
\frac{
\displaystyle \int_{E_{\min}}^{E_{\max}}
J(E)P_{\mathrm{surv}}(E)T(E,X(\phi,\lambda,t))S(E)\,dE
}{
\displaystyle \int_{E_{\min}}^{E_{\max}}
J(E)P_{\mathrm{surv}}(E)T(E,X_{0,\mathrm{ref}})S(E)\,dE
} .
\end{equation}
We use $r(\phi,\lambda,t)$ to construct the global response map and compare individual stations. The energy limits are selected from the range covered by the input datasets, $E_{\min}=50\,\mathrm{MeV}$ and $E_{\max}=10000\,\mathrm{MeV}$ as the default values. The lower limit corresponds to a neutron survival probability of approximately 18\%; the user can change the lower integration limit $E_{\min}$ within this energy range. The integral is evaluated numerically using the trapezoidal rule with 700 logarithmically spaced energy points over this range. For each event, $R(X)$ is precomputed at 1500 uniformly spaced slant atmospheric depths between 100 and $12{,}000\,\mathrm{g\,cm^{-2}}$. The upper limit is chosen for numerical convenience. For the default energy limits and reference atmospheric depth, the extrapolated relative response falls to $10^{-10}$ at slant atmospheric depths of approximately $3300$--$3500\,\mathrm{g\,cm^{-2}}$ for the spectral indices considered in Section~\ref{sec:spectral-index}. For the global response map, we calculate the slant atmospheric depth at each sunlit point of a geographical grid with a spacing of $0.5^\circ$ in both latitude and longitude. We obtain $R(X)$ by linear interpolation of $\log_{10}R$ in $X$ and normalize it to $R(X_{0,\mathrm{ref}})$ to obtain the relative response.

\subsection{The Alternative Response Model}
\label{sec:artamonov}
For the alternative model, we use the 6NM64 yield function of \citeA{artamonov2016neutron}, computed through a Monte Carlo simulation of atmospheric particle cascades using the GEANT4-based PLANETOCOSMICS code. In their computation, the fluxes of secondary particles (n,p, $\pi^{+,-}$, $\mu$) at the detector altitude are convolved with the detector effective area, taking into account the energies and angles of incidence of these particles. The yield function depends independently on the solar zenith angle and the vertical atmospheric depth, which we denote by $Y(E,z,X_0)$ ($\mathrm{counts\,m^2}$) for a unit flux of solar neutrons at Earth's orbit. 

Since $Y(E,z,X_0)$ includes both atmospheric particle transport and the detector response, it replaces the product $T(E,X)S(E)$ in Equation~\eqref{eq:response}. Therefore, the modeled signal is given by
\begin{equation}
R_A(z,X_0) = \int_{E_{\min}}^{E_{\max}} J(E)P_{\mathrm{surv}}(E)Y(E,z,X_0)\,dE .
\end{equation}
Following the normalization described in Section~\ref{sec:atm-depth}, we write the relative response as
\begin{equation}
r(\phi,\lambda,t) =\frac{ R_A(z(t),X_0) }{ R_A(0,X_{0,\mathrm{ref}})} .
\end{equation}
The yield functions in Tables~A1--A3 of \citeA{artamonov2016neutron} are tabulated at vertical atmospheric depths of 500, 700, and $1000\,\mathrm{g\,cm^{-2}}$ and at solar zenith angles of $0^\circ$, $15^\circ$, $30^\circ$, $45^\circ$, and $60^\circ$. We use 0.3--10~GeV as the default integration range since the yield function at $1000\,\mathrm{g\,cm^{-2}}$ is tabulated only down to 300~MeV. The corresponding neutron survival probability at 300~MeV is $\sim 52$\%. The effect of excluding neutrons below 300~MeV on the relative response is examined using the default model in Section~\ref{sec:spectral-index}. However, the user can change the lower integration limit within this range. For each tabulated vertical atmospheric depth, we interpolate $\log_{10}Y$ linearly in $z$ and in $\log_{10}E$. Then, $R_A$ is evaluated numerically using the same integration scheme as in the default model. We construct a two-dimensional lookup table of $\log_{10}R_A$ at the three tabulated vertical atmospheric depths and at solar zenith angles from $0^\circ$ to $60^\circ$ with a spacing of $0.05^\circ$. For intermediate values of $X_0$ and $z$, we interpolate $\log_{10}R_A$ linearly in both variables. When the vertical atmospheric depth exceeds $1000\,\mathrm{g\,cm^{-2}}$, we extrapolate $\log_{10}R_A$ linearly in $X_0$ up to the standard sea-level atmospheric depth of $1033.23\,\mathrm{g\,cm^{-2}}$, using the slope of $\log_{10}R_A$ between 700 and $1000\,\mathrm{g\,cm^{-2}}$ at the corresponding solar zenith angle.

The extrapolation in atmospheric depth follows the attenuation trend established by the tabulated values but the angular dependence of the yield function cannot be described singly by slant atmospheric depth. Therefore, extrapolating beyond tabulated range would entail additional assumptions about angular dependence of the atmospheric cascade and detector response. As such, we restrict the angular coverage of the alternative model to $60^\circ$ and the minimum vertical atmospheric depth to $500\,\mathrm{g\,cm^{-2}}$, the latter is sufficient to cover all the neutron monitor stations considered in this work. Sunlit stations outside the coverage of this model are identified separately in the global response maps and station outputs, and their relative responses are left undefined.

\section{Results}

\subsection{Global Response Patterns and Neutron Monitor Sensitivity}

\begin{figure}[htbp]
    \centering

    \begin{subfigure}[t]{0.9\textwidth}
        \centering
        \phantomsubcaption\label{fig:global_response_a}
        \makebox[\linewidth][l]{\textbf{(a)}}\par
        \includegraphics[width=\linewidth]{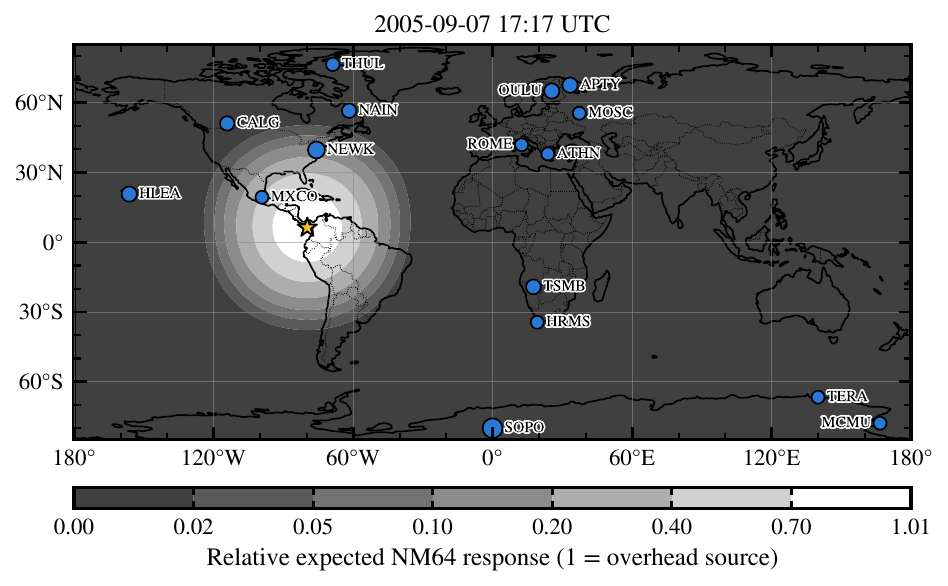}
    \end{subfigure}

    \vspace{0.2cm}

    \begin{subfigure}[t]{0.9\textwidth}
        \centering
        \phantomsubcaption\label{fig:global_response_b}
        \makebox[\linewidth][l]{\textbf{(b)}}\par
        \includegraphics[width=\linewidth]{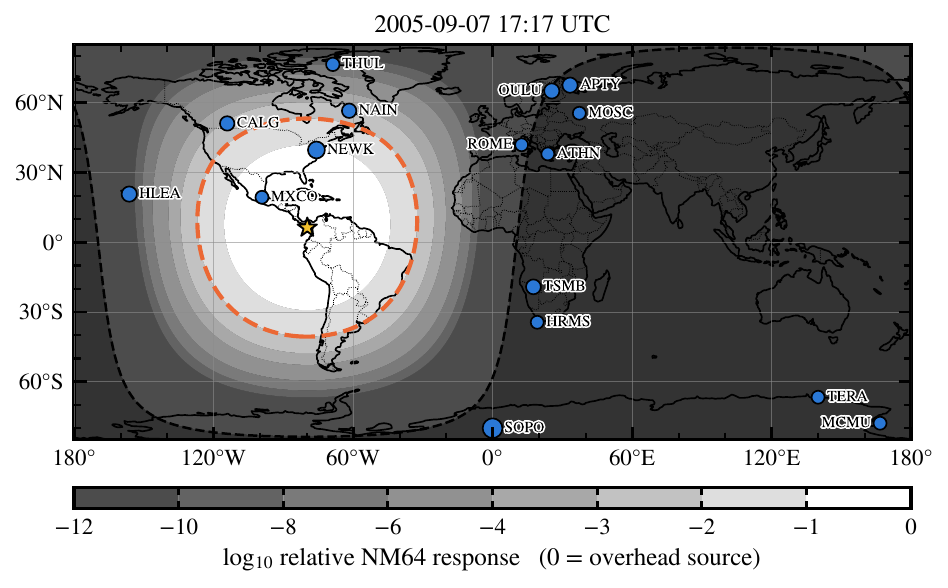}
    \end{subfigure}

    \caption{Global distribution of the relative solar-neutron NM64 response for the event of September 7, 2005 at 17:17 UTC, with the reported spectral index of $\alpha=3.8$ \protect \cite{watanabe2007highly}, obtained using the default response model over the energy range of 50~MeV--10~GeV. (a) Relative response on a linear scale. (b) The same quantity on a logarithmic scale showing the weakening of the response towards the day-night terminator where the orange contour represents 1\% of the overhead response. All responses are normalized to the overhead reference at $1030\,\mathrm{g\,cm^{-2}}$.}
    \label{fig:global_response}
\end{figure}

The default model is applied to the solar neutron event of September 7, 2005 to examine the global distribution of the relative NM64 response. The response is evaluated at the reported flare onset time of 17:17 UTC, where we use the spectral index of $\alpha=3.8$, obtained from a fit to the neutron spectrum above 100 MeV under the assumption of impulsive neutron production \cite{watanabe2007highly}. Figure~\ref{fig:global_response}\subref{fig:global_response_a} and \subref{fig:global_response_b}  demonstrates the geographic extent of the modeled response. As expected, the response is strongest near the subsolar point and decreases rapidly with increasing solar zenith angle due to increasing slant depth. The Figure~\ref{fig:global_response}\subref{fig:global_response_a} is in linear scale to emphasize the region of strongest response, while Figure~\ref{fig:global_response}\subref{fig:global_response_b} shows the same response in logarithmic scale to illustrate the weakening response towards the day--night terminator. For this particular event, with the reported spectral index of $\alpha=3.8$, the normalized response falls to $10^{-2}$ at a solar zenith angle of approximately $47^\circ$ and to $10^{-4}$ at approximately $59^\circ$. This tells us that although the Sun is above the horizon for a relatively large geographical area, the expected NM64 response is suppressed strongly as we move away from the subsolar point.

\begin{figure}[htbp]
    \centering

    \begin{subfigure}[t]{0.9\textwidth}
        \centering
        \phantomsubcaption\label{fig:station_response_a}
        \makebox[\linewidth][l]{\textbf{(a)}}\par
        \includegraphics[width=\linewidth]{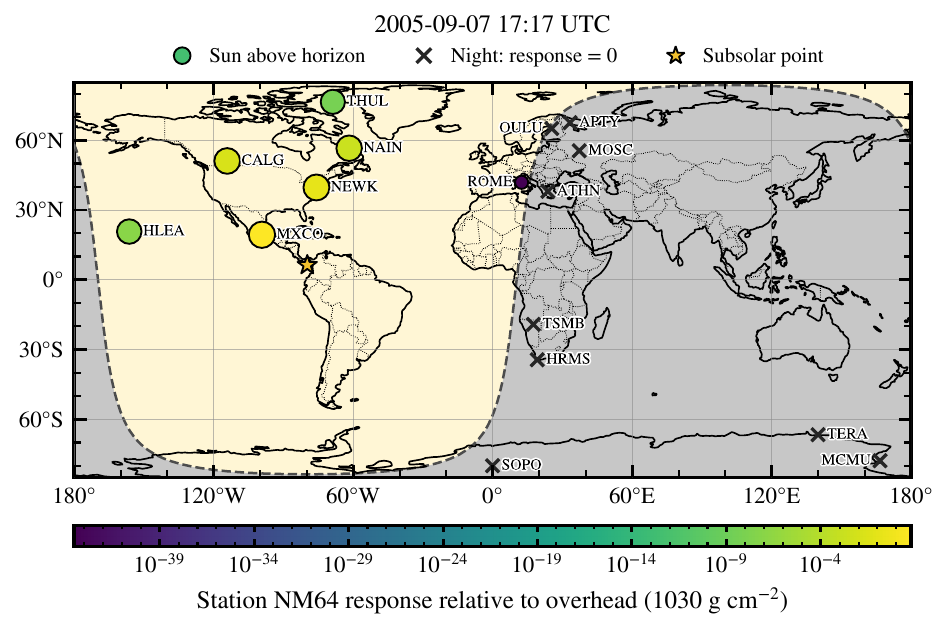}
    \end{subfigure}

    \vspace{0.2cm}

    \begin{subfigure}[t]{0.9\textwidth}
        \centering
        \phantomsubcaption\label{fig:station_response_b}
        \makebox[\linewidth][l]{\textbf{(b)}}\par
        \includegraphics[width=\linewidth]{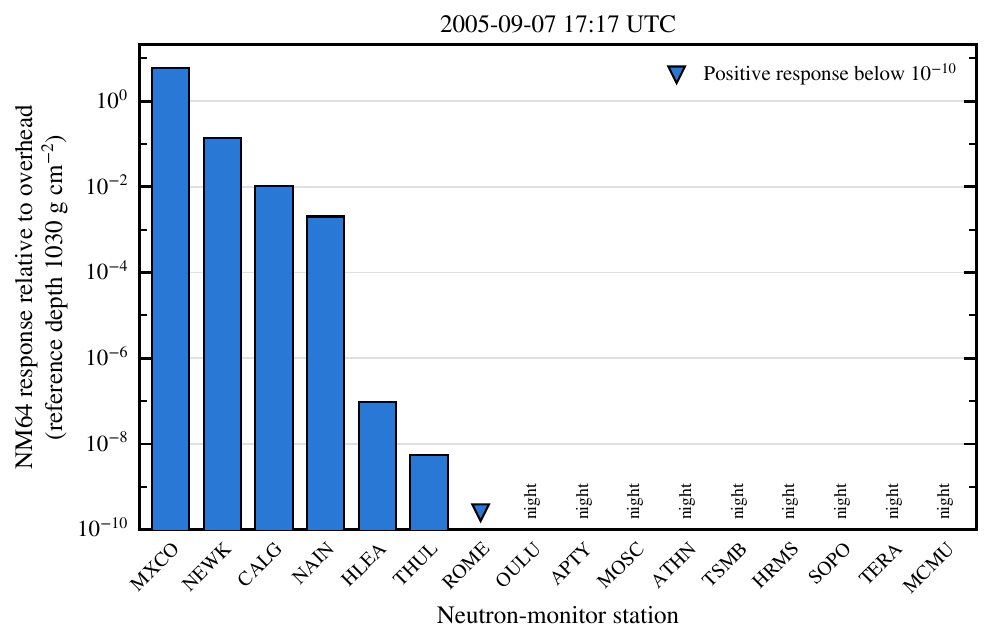}
    \end{subfigure}

    \caption{Station-specific relative NM64 response to solar neutrons for the September 7 2005 at 17:17 UTC event, with the reported spectral index of $\alpha=3.8$ \protect \cite{watanabe2007highly}, using the default response model over energies 50~MeV--10~GeV. (a) Relative responses at individual neutron monitor stations, taking into account altitude-dependent atmospheric depths. (b) Station responses arranged in decreasing order, with positive responses below $10^{-10}$ represented by downward-pointing triangles, while night-side stations have zero response. All responses are normalized to the overhead reference at $1030\,\mathrm{g\,cm^{-2}}$.}
    \label{fig:station_response}
\end{figure}

Figure~\ref{fig:station_response}\subref{fig:station_response_a} and \subref{fig:station_response_b} show the relative responses at individual neutron monitor stations. These station specific results have substantial differences in the responses because of a combined effect of solar zenith angle and station altitude. For this particular event, Mexico (MXCO) has the highest normalized response of $\sim 6.0$ among the 16 modeled stations, followed by Newark (NEWK) at $\sim 1.4 \times 10^{-1}$. The effect of altitude can be deciphered from the difference in modeled response between Calgary (CALG, 1123~m) and Nain (NAIN, 46~m). Although both have similar zenith angles of $\sim 53^\circ$ and $\sim 52^\circ$ respectively, CALG's response ($1.0\times10^{-2}$) is roughly five times that of NAIN ($2.0\times10^{-3}$) for this event. On the other hand, Haleakala (HLEA) despite being a high-altitude station displays a much smaller response ($9.5\times10^{-8}$) owing to its large solar zenith angle ($\sim75^\circ$) for this event. As expected, stations that were on the night side show zero response. 

\begin{figure}[htbp]
    \centering
    \includegraphics[width=0.65\textwidth]{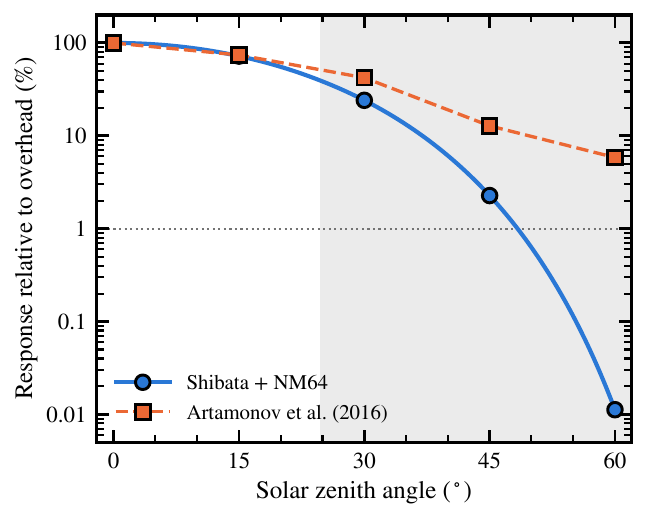}
    \caption{Comparison of the angular responses obtained using the default response model and the alternative response model based on the 6NM64 yield function of \protect\citeA{artamonov2016neutron}, for a vertical atmospheric depth of $1000\,\mathrm{g\,cm^{-2}}$ and $\alpha=3.8$, over the energy range of 0.3--10~GeV. Both modeled signals are normalized to their respective overhead values. The shaded region indicates solar zenith angles where the slant atmospheric depth exceeds $1100\,\mathrm{g\,cm^{-2}}$, beyond which the Shibata attenuation is extrapolated. The dotted horizontal line represents 1\% of the overhead signal.}
    \label{fig:angular_benchmark}
\end{figure}

We have further compared the normalized angular responses obtained using the default and the alternative response models. Both responses were evaluated using $\alpha=3.8$ at a vertical atmospheric depth of $1000\,\mathrm{g\,cm^{-2}}$, with the same neutron survival probability and the energy range of 0.3--10~GeV, normalized to their overhead values (Figure~\ref{fig:angular_benchmark}). At $15^\circ$, the responses are 72\% and 74\% of their overhead values for the default and the alternative models, respectively. At $30^\circ$, they are 24\% and 42\%, while at $60^\circ$, they are 0.011\% and 5.8\%. We note that the difference becomes substantial at larger zenith angles, reaching a factor of approximately 520 at $60^\circ$. For zenith angles that exceed approximately $24.6^\circ$, the default model relies on the extrapolation of the atmospheric transmission, as indicated by the shaded region in Figure~\ref{fig:angular_benchmark}.

To examine whether slant depth alone is sufficient to determine the relative response in the alternative model, we compare different combinations of vertical atmospheric depth and solar zenith angle that yield nearly identical slant depths. By construction, the default model predicts nearly identical responses for these configurations, irrespective of the individual values of $X_0$ and $z$. Using the same spectral index, energy range, and reference atmospheric depth as in Figure~\ref{fig:angular_benchmark}, we consider $X_0=700\,\mathrm{g\,cm^{-2}}$ at $z=45^\circ$ and $X_0=500\,\mathrm{g\,cm^{-2}}$ at $z=60^\circ$, corresponding to slant atmospheric depths of approximately 989 and $997\,\mathrm{g\,cm^{-2}}$, respectively. As expected, the default model yields similar normalized responses of 1.11 and 1.02. In contrast, the alternative model yields substantially different responses of 2.49 and 8.65, respectively. This indicates that, in the alternative model, the dependence on vertical atmospheric depth and solar zenith angle cannot be reduced to a dependence on slant atmospheric depth alone. Moreover, as neither model requires extrapolation in atmospheric depth for these calculations, the discrepancy between the two models cannot be attributed solely to the extrapolation of the Shibata atmospheric transmission to greater depths.

Despite the differences in the angular responses of the two models, we examine whether both models identify the same neutron monitor station with the highest relative response. For this comparison, we consider ten historical solar neutron events spanning 1982--2005 \cite[Table~1 and references therein]{lario2012estimation}. We evaluate both response models using the reported event times and spectral indices, the altitude-dependent vertical atmospheric depths of the stations, and the common energy range of 0.3--10~GeV.
For all historical events, we use the same set of 16 station locations irrespective of their operational status at the time of each event. Furthermore, we restrict the comparison to stations within the angular coverage of the alternative model ($z\leq60^\circ$). Of the ten historical events, eight have at least two stations satisfying this criterion. For the event of 22 March 1991, only Haleakala satisfies this criterion, while for the event of 4 June 1991, none of the stations considered satisfies it. Table~\ref{tab:historical_station_ranking} shows that both response models identify the same first- and second-ranked stations in all eight events within the considered station sample, despite the differences in their predicted relative responses. We note that the historical-event comparison is done to demonstrate the robustness of station selection across both the response models, rather than to provide an independent validation against observed neutron monitor counts.

To investigate the sensitivity of station selection to the assumed source spectrum, we have repeated the comparison using spectral indices $\alpha=3$, 4, and 5. In all eight events, both response models identify the same highest-ranked station as obtained using the reported spectral indices. 

\begin{table}[htbp]
    \caption{First- and second-ranked neutron monitor stations obtained using the two response models for the eight historical solar neutron events with at least two modeled stations within $60^\circ$ of the subsolar point. Both models give identical first- and second-ranked stations for these events.}
    \label{tab:historical_station_ranking}
    \centering
    \begin{tabular}[t]{l c c c c}
        \hline
        UTC event time & $\alpha$ & Eligible stations &
        First-ranked station & Second-ranked station \\
        \hline
        1982-06-03 11:43 & 4.0 & 8 & ATHN$^{a}$ & ROME \\
        1990-05-24 20:48 & 2.9 & 4 & HLEA & MXCO \\
        2000-11-24 14:51 & 4.2 & 2 & TSMB & HRMS \\
        2001-08-25 16:23 & 3.1 & 4 & MXCO & NEWK \\
        2003-10-28 09:51 & 3.8 & 4 & TSMB & HRMS \\
        2003-11-02 17:03 & 7.0 & 2 & MXCO & NEWK \\
        2003-11-04 19:29 & 3.9 & 2 & MXCO & HLEA \\
        2005-09-07 17:17 & 3.8 & 4 & MXCO & NEWK \\
        \hline
        \multicolumn{5}{l}{\footnotesize $^{a}$ ATHN was not operational at the time of the 1982 event.} \\
        \multicolumn{5}{l}{\footnotesize Source: NMDB (\url{https://www.nmdb.eu/station/athn/}).}
    \end{tabular}
\end{table}

\begin{figure}[htbp]
    \centering

    \begin{subfigure}[t]{0.9\textwidth}
        \centering
        \phantomsubcaption\label{fig:artamonov_event_a}
        \makebox[\linewidth][l]{\textbf{(a)}}\par
        \includegraphics[width=\linewidth]{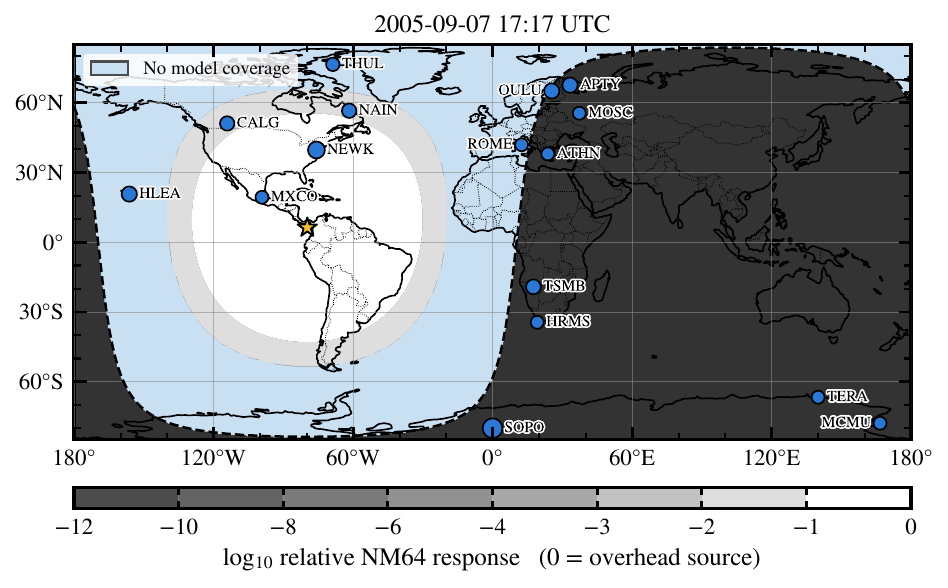}
    \end{subfigure}

    \vspace{0.2cm}

    \begin{subfigure}[t]{0.9\textwidth}
        \centering
        \phantomsubcaption\label{fig:artamonov_event_b}
        \makebox[\linewidth][l]{\textbf{(b)}}\par
        \includegraphics[width=\linewidth]{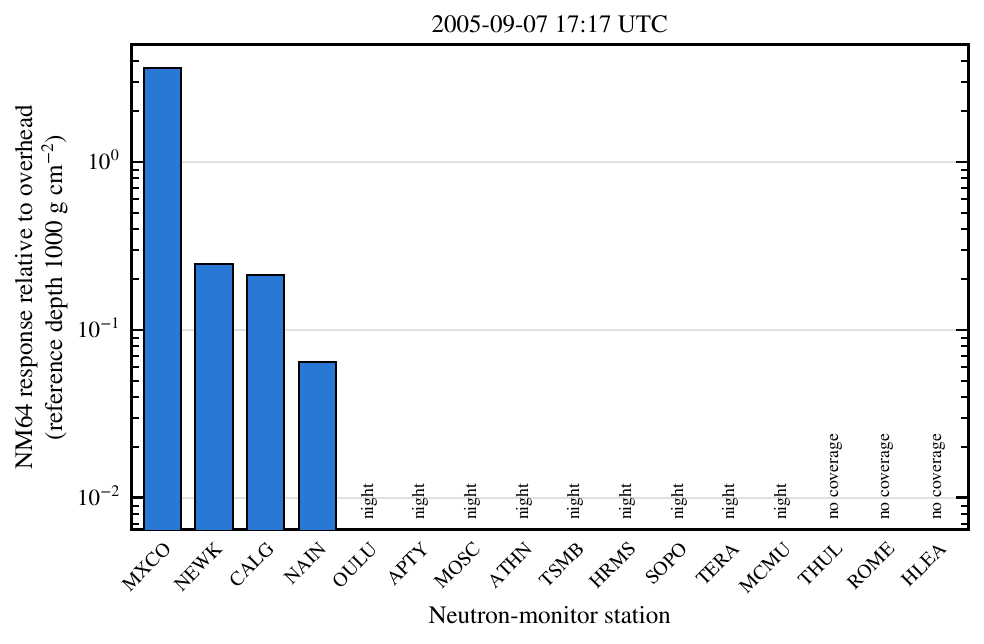}
    \end{subfigure}

    \caption{Relative response for the September 7, 2005 at 17:17 UTC solar neutron event with $\alpha=3.8$, using the alternative response model over energies 0.3--10~GeV. (a) Global relative response at a vertical atmospheric depth of $1000\,\mathrm{g\,cm^{-2}}$ on a logarithmic scale. The light blue region indicates the sunlit region outside the angular coverage of the model. (b) Station-specific responses accounting for altitude-dependent atmospheric depths, arranged in decreasing order for stations within the model coverage. Night-side stations and sunlit stations outside the model coverage are indicated separately. All modeled signals are normalized to the overhead reference at $1000\,\mathrm{g\,cm^{-2}}$.}
    \label{fig:artamonov_event}
\end{figure}

We revisit the solar-neutron event of September 7, 2005 using the alternative response model (Figure~\ref{fig:artamonov_event}). Of the seven sunlit stations, four lie within this coverage: MXCO, NEWK, CALG, and NAIN, which are ranked in the same order as in Figure~\ref{fig:station_response}\subref{fig:station_response_b}. The remaining three sunlit stations (HLEA, THUL, and ROME) lie outside the angular coverage of the alternative model. However, the relative responses of the four stations differ between the two models. When evaluated over the common energy range of 0.3--10~GeV and expressed relative to the modeled signal at MXCO, the default model yields responses of 3.0\%, 0.26\%, and 0.053\% for NEWK, CALG, and NAIN, respectively, whereas the alternative model yields 6.8\%, 5.8\%, and 1.8\%. Thus, although both models identify the same highest-response station for this event, the alternative model predicts considerably higher relative responses for the stations at larger solar zenith angles.

\subsection{Dependence of the Relative Response on the Spectral Index}
\label{sec:spectral-index}
\begin{figure}[htbp]
    \centering

    \begin{subfigure}[t]{0.48\textwidth}
        \centering
        \phantomsubcaption\label{fig:spectral_index_response_a}
        \makebox[\linewidth][l]{\textbf{(a)}}\par
        \includegraphics[width=\linewidth]{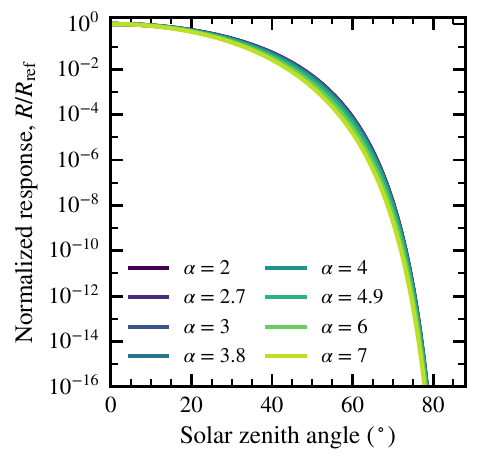}
    \end{subfigure}
    \hfill
    \begin{subfigure}[t]{0.48\textwidth}
        \centering
        \phantomsubcaption\label{fig:spectral_index_response_b}
        \makebox[\linewidth][l]{\textbf{(b)}}\par
        \includegraphics[width=\linewidth]{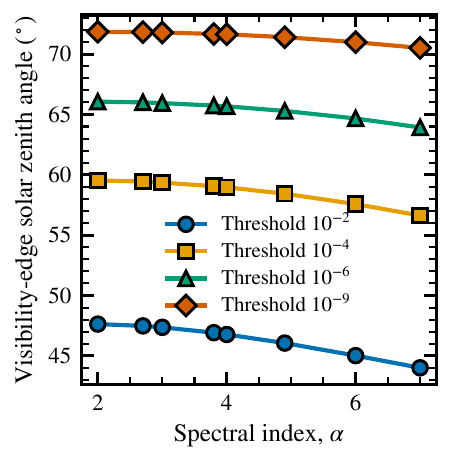}
    \end{subfigure}

    \caption{(a) Normalized solar neutron response as a function of solar zenith angle for different values of the spectral index. The modeled signal is normalized to its value at zero zenith angle. (b) Solar zenith angle at which the normalized response falls below a certain threshold as a function of spectral index. Both panels come from the default model over energies 50~MeV--10~GeV at a vertical atmospheric depth $1030\,\mathrm{g\,cm^{-2}}$.}
    \label{fig:spectral_index_response}
\end{figure}

The normalized solar neutron response is evaluated using the default model for spectral indices ranging $\alpha=2$--$7$, over the energies 50~MeV--10~GeV at a fixed vertical atmospheric depth of $1030\,\mathrm{g\,cm^{-2}}$ to investigate the effect of assumed energy distribution on the modeled response. The effect of this change is small when the solar zenith angle is low, where the atmospheric path is relatively short. However, as the zenith angle increases, the atmospheric depth along the solar neutron path increases and the energy dependence of the atmospheric transmission becomes more important. Consequently, the response curves in Figure~\ref{fig:spectral_index_response}\subref{fig:spectral_index_response_a} begin to separate more clearly at larger zenith angles.

This dependence is also evident when the response is expressed in terms of a fixed normalized-response level (Figure~\ref{fig:spectral_index_response}\subref{fig:spectral_index_response_b}). For each spectral index, the solar zenith angle at which the response falls below a specified value is determined. Lower response levels extend to larger zenith angles, giving a broader modeled response region. At the same response level, the corresponding edge angle decreases as the spectral index increases. In the calculations shown here, the $10^{-2}$ contour lies at $47.6^\circ$ for $\alpha=2$ and $44.0^\circ$ for $\alpha=7$, while the corresponding angles for the $10^{-4}$ contour are $59.5^\circ$ and $56.6^\circ$. This is a consequence of lower-energy neutrons being attenuated more strongly in the atmosphere; since a steeper spectrum (larger $\alpha$) carries higher numbers of such neutrons, so its response falls more rapidly with increasing zenith angle. The threshold crossing happens at atmospheric depths beyond the tabulated range of \citeA{shibata1994}; therefore the calculated angular extent depends on the extrapolation of the atmospheric attenuation. 

This investigation is extended with the alternative model too, over energies, 0.3--10~GeV and at a vertical atmospheric depth of $1000\,\mathrm{g\,cm^{-2}}$. In the default model, when $\alpha$ varies from 2 to 7, the normalized response at $z=60^\circ$ decreases from 0.0099\% to 0.0019\% over the energy range of 50~MeV--10~GeV. However, if the lower energy limit is increased to 300~MeV, the normalized response instead increases slightly from 0.0103\% to 0.0122\%. This shows that for the default model, normalized response dependence on the spectral index is sensitive to the contribution of neutrons below 300~MeV. On the other hand, over the same energy range of 0.3--10~GeV, the alternative model shows an increase from 2.3\% to 8.5\% at $z=60^\circ$. So, the normalized response dependence on the spectral index is both sensitive to the lower energy limit and the response model.  

\section{Discussion}
For the confirmed solar neutron event of September 7, 2005 \cite{watanabe2007highly}, the model showed that Mexico City neutron monitor (MXCO) had the highest relative response among the 16 stations considered. This demonstrates how the relative response can help to identify stations for a candidate event. The significance of any excess must then be measured from the actual counts recorded by the station along with other background information. 

We found through the equal slant depth comparison that the difference between the two response models cannot be solely attributed to the extrapolation of the atmospheric transmission in the default model. A possible explanation could be that secondary particles produced by obliquely incident neutrons may not travel in the direction of incident neutron, and instead reach the detector through smaller atmospheric depths. A similar underestimation was discussed by \citeA{usoskin1997world} for large solar zenith angle by an exponential attenuation model, who attributed it to the contribution of secondary nucleons scattered into large angles. Additionally, in the default model, the NM64 yield function is evaluated at the energy of the incident neutron which does not explicitly take into account the energy distribution and particle composition of the secondary particles that reach the detector. The latter effects are taken into account by \citeA{artamonov2016neutron} in their yield function which may contribute to the difference in the relative responses at the larger solar zenith angles. 

Using a scaled reference neutron spectrum, for stations spanning solar zenith angles $\sim 30^\circ$--$65^\circ$, a good agreement was reported by \cite{artamonov2016neutron} between their modeled and measured peak count rates for the solar neutron event of 24 May, 1990. Using their reported atmospheric depths and solar zenith angles, we compare the two response models with $\alpha=2.9$ over the common energy range of 0.3--10~GeV. We find that for five stations between $48^\circ$ and $57^\circ$, the alternative model predicts responses approximately 9--98 times higher than the default model, when normalized to the respective modeled signals at Mexico City. Therefore, we suggest users to not exclude stations at larger solar zenith angles solely on the basis of a low response predicted by the default model. Nevertheless, the agreement between the two response models in identifying the highest-ranked station within their common angular coverage supports the primary application of SNOW i.e., to identify favorable neutron monitor stations for solar neutron studies. 

We retain the Shibata-based model as the default because it provides relative response estimates across the entire sunlit hemisphere. However, we recommend using the alternative model for quantitative comparisons within its tabulated domain because of its more comprehensive treatment of atmospheric particle cascades and detector response.

SNOW is released as a Python-based tool with both response models accessible through a command-line option. For example, the solar neutron event of September 7 2005 results can be generated with the command
\begin{verbatim}
python solar_neutron_response.py --time "2005-09-07 17:17" \
    --alpha 3.8 --response-model shibata
\end{verbatim}
where the response model can be set to \texttt{artamonov} to use the alternative model. The outputs include global response maps, station-specific response plots and numerical response tables, and an animation of the evolution of the global response over a day. Furthermore, for a catalog of ten confirmed historical solar neutron events spanning 1982--2005 \cite[Table~1 and references therein]{lario2012estimation}, an accompanying Python script generates the global response maps and ranks the modeled stations by their expected relative response using either response model, with the reported flare/event times and source spectral indices for these events. Users can augment the station list by adding the geographic coordinates and elevations of additional monitors, using metadata from the Neutron Monitor Database (NMDB, \url{https://www.nmdb.eu/station/}).

SNOW could be integrated into near real-time space weather monitoring systems by coupling its global response maps with solar flare observations and neutron monitor count rates from NMDB. One such planned integration is within PSWC. Furthermore, when combined with models of the neutron monitor response to charged solar energetic particles, the framework could assist in distinguishing the contributions of solar neutrons and charged particles during ground-level enhancement events.

\section{Conclusion}
We have developed SNOW (Solar Neutron Observability Worldmap), a numerical tool to estimate the relative responses of ground-based neutron monitors to solar neutrons. We found that the normalized solar neutron signal depends strongly on the solar zenith angle and station altitude, while its dependence on the spectral index is sensitive to the energy range and response model. However, both response models identify the same highest-ranked station in all eight historical events with at least two stations within their common angular coverage, despite the differences in the relative responses at larger solar zenith angles. Also, the highest-ranked station remains unchanged in both models when the source spectral index is varied for these events. Therefore, SNOW can be used to quickly identify favorable neutron monitor stations for solar neutron studies and will be integrated into the Pacific Space Weather Center for Mission Support (PSWC), currently under development at the University of Hawai`i at M\=anoa.

\appendix
\section{Neutron Survival Probability}
\label{app:neutron-survival}
A free neutron is unstable as it undergoes $\beta^-$ decay through the weak interaction:
\begin{equation}
n \rightarrow p + e^{-} + \bar{\nu}_e ,
\end{equation}
where $\bar{\nu}_e$ is an electron antineutrino. A free neutron survives on average $\tau_n = 879.4\,\mathrm{s}$ in its rest frame. The fundamental radioactive decay equation is written as
\begin{equation}
N(t') = N_0 \exp(-\lambda t')
= N_0 \exp\left(-\frac{t'}{\tau_n}\right),
\end{equation}
where $N_0$ is the number of particles at the start of the decay process (i.e. at $t'=0$), $N(t')$ is the number of particles remaining after proper time $t'$, and $\lambda$ is the decay constant, which is the reciprocal of $\tau_n$.

The survival probability is the probability that a neutron survives for a proper time $t'$. It is given as
\begin{equation}
P_{\mathrm{surv}}(t')
= \frac{N(t')}{N_0}
= \exp\left(-\frac{t'}{\tau_n}\right).
\end{equation}
Due to time dilation, a moving neutron (at a speed $v$ with respect to our frame) that lives for $\tau_n$ in its own frame, appears to live for $\tau_{\mathrm{lab}} = \gamma \tau_n$ in our frame on Earth. Here, 
\begin{equation}
\gamma = \frac{1}{\sqrt{1-\beta^2}},
\qquad
\beta = \frac{v}{c}.
\end{equation}
Since the proper time and the time measured in the Earth's frame are related by $t'=t/\gamma$, the survival probability becomes
\begin{equation}
P_{\mathrm{surv}}(t)
= \exp\left(-\frac{t}{\gamma\tau_n}\right).
\end{equation}
The flight distance from the Sun to the Earth is taken as $L = 1\,\mathrm{AU}$. Thus,
\begin{equation}
t = t_{\mathrm{flight}}
= \frac{L}{v}
= \frac{L}{\beta c}.
\end{equation}
Therefore,
\begin{equation}
P_{\mathrm{surv}}
= \exp\left(-\frac{L}{\beta\gamma c\tau_n}\right).
\end{equation}
We can also represent $P_{\text{surv}}$ as a function of the relativistic kinetic energy of the neutron, i.e. $E_k$. The total energy of the neutron is given by $E_{\mathrm{tot}} = \gamma m_n c^2 = E_k + m_n c^2$, where $m_n c^2$ is the neutron's rest energy. Therefore,
\begin{equation}
E_k = (\gamma - 1)m_n c^2,
\end{equation}
which gives,
\begin{equation}
\gamma(E_k) = 1 + \frac{E_k}{m_n c^2}.
\end{equation}
Thus, we represented $\gamma$ as a function of $E_K$, i.e. $\gamma(E_k)$, which makes $\beta$ a function of $E_k$ too, i.e.
\begin{equation}
\beta(E_k) =
\sqrt{1-\frac{1}{\gamma(E_k)^2}}.
\end{equation}
Therefore, we can finally express the $P_{\text{surv}}(E_k)$ as
\begin{equation}
P_{\text{surv}}(E_k) = \exp\left(- \frac{t_{\text{flight}}(E_k)}{\gamma(E_k) \tau_n}\right) = \exp\left(- \frac{L}{\beta(E_k) \gamma(E_k) c \tau_n}\right) = \exp\left(- \frac{t_\gamma}{\beta(E_k) \gamma(E_k) \tau_n}\right) ,
\end{equation}
where $t_\gamma = \dfrac{L}{c}$ is the Sun-to-Earth travel time of light. The fixed Sun--Earth distance of $1\,\mathrm{AU}$ leads to a maximum relative error in $P_{\mathrm{surv}}$ of $\sim 3$\% at 50~MeV and $\sim 2$\% at 100~MeV and decreases with increasing energy.

\section{Atmospheric Depth}
\label{app:atmospheric-depth}

The vertical atmospheric depth is calculated first, followed by a correction for the inclined path of the incoming neutrons to obtain the slant atmospheric depth. For a plane parallel atmosphere, the slant depth can be written as
\begin{equation}
X(h,z)=\frac{X_0(h)}{\cos z},
\end{equation}
where $X_0(h)$ is the vertical atmospheric depth at detector altitude $h$, and $z$ is the solar zenith angle. This expression becomes singular as $z$ approaches $90^\circ$ and therefore does not adequately describe the atmosphere for trajectories close to the horizon. We instead use the closed-form approximation of \citeA{kasten1989} for the relative air mass, which helps us to take atmospheric curvature into account without numerically integrating the atmospheric density along each trajectory.
\begin{equation}
M(z)= \frac{1+0.50572(96.07995)^{-1.6364}} {\cos z+0.50572(96.07995-z_{\mathrm{deg}})^{-1.6364}},
\end{equation}
where $z_{\mathrm{deg}}$ denotes the geometric solar zenith angle expressed in degrees. The normalization factor in the numerator ensures that $M(0^\circ)=1$, so that the slant atmospheric depth is equal to the vertical atmospheric depth for vertically incident neutrons. The slant atmospheric depth is then
\begin{equation}
X(h,z)=X_0(h)M(z)
\end{equation}
The altitude dependence of the atmospheric pressure is obtained using the standard lapse-rate relation,
\begin{equation}
T(h)=T_0-\Gamma h,
\end{equation}
where $T_0=288.15\mathrm{K}$ is the standard sea-level temperature and $\Gamma=0.0065\,\mathrm{K\,m^{-1}}$ is the standard lapse rate. Using hydrostatic equilibrium and the ideal-gas relation for dry air, we obtain
\begin{equation}
\frac{dP}{dh} =-\rho g
=-\frac{Pg}{R_d T(h)},
\end{equation}
where $\rho$ is the atmospheric mass density, $g$ is the gravitational acceleration, and $R_d$ is the specific gas constant for dry air. The corresponding pressure profile is
\begin{equation}
P(h) = P_0 \left( 1-\frac{\Gamma h}{T_0} \right)^{g/(R_d\Gamma)},
\end{equation}
where $P_0=1013.25\,\mathrm{hPa}$ is the standard sea-level pressure. Using the standard-atmosphere values gives $\dfrac{g}{R_d\Gamma}=5.25588$, and hence
\begin{equation}
P(h) = 1013.25 \left( 1-\frac{0.0065h}{288.15} \right)^{5.25588} \,\mathrm{hPa},
\end{equation}
where $h$ is the detector altitude in meters. At sea level, the standard pressure of $1013.25\,\mathrm{hPa}$ corresponds to a vertical atmospheric depth of $1033.23\,\mathrm{g\,cm^{-2}}$. Therefore, the vertical atmospheric depth at altitude $h$ is
\begin{equation}
\begin{aligned}
X_0(h) &=P(h) \left( \frac{1033.23\,\mathrm{g\,cm^{-2}}} {1013.25\,\mathrm{hPa}} \right)\\
&= 1033.23 \left( 1-\frac{0.0065h}{288.15} \right)^{5.25588} \,\mathrm{g\,cm^{-2}}.
\end{aligned}
\end{equation}

\section{Interpolation and Extrapolation of the Input Tables for the Default Model}
\label{app:interpolation}
The atmospheric transmission $T(E,X)$ is provided at discrete energies and atmospheric depths, and the NM64 response function $S(E)$ is given at discrete energies. Some entries in the digitized table are marked as -1, indicating that the corresponding transmission values fall below the plotted lower limit of Figure~5 of \citeA{shibata1994}, where $T<2\times10^{-6}$. These entries are treated as missing values and are not used directly in the interpolation. We find these values by interpolation in $\log_{10}T$ along the atmospheric depth direction at fixed energy.

For a fixed energy, the transmission between two available atmospheric depths, $X_j$ and $X_{j+1}$, is obtained by linear interpolation in $\log_{10}T$,
\begin{equation}
\begin{aligned}
    \log_{10}T(E,X) &= (1-f)\log_{10}T(E,X_j) + f\log_{10}T(E,X_{j+1}), \\
    \text{where } f &= \frac{X-X_j}{X_{j+1}-X_j}.
\end{aligned}
\end{equation}
The same procedure was applied in the energy direction. For a required energy $E$ lying between two energies $E_i$ and $E_{i+1}$, the transmission was interpolated using
\begin{equation}
\begin{aligned}
    \log_{10}T(E,X) &= (1-g)\log_{10}T(E_i,X) + g\log_{10}T(E_{i+1},X), \\
    \text{with } g &= \frac{\log_{10}E-\log_{10}E_i}{\log_{10}E_{i+1}-\log_{10}E_i}.
\end{aligned}
\end{equation}
The two one-dimensional operations provide the required bilinear interpolation in the $(\log_{10}E,X)$ space. The NM64 response function, $S(E)$, is also given at discrete energies. For an energy between two values $E_i$ and $E_{i+1}$, the response is interpolated in logarithmic energy and logarithmic response as
\begin{equation}
\begin{aligned}
    \log_{10}S\left(E\right) & = \left(1-g\right)\log_{10}S\left(E_i\right)
    + g\log_{10}S\left(E_{i+1}\right), \\
    \text{where } g & = \dfrac{\log_{10}E - \log_{10}E_i}{\log_{10}E_{i+1} - \log_{10}E_i}.
\end{aligned}
\end{equation}
The deepest atmospheric column digitized from Figure~5 of \citeA{shibata1994} is $1100\,\mathrm{g\,cm^{-2}}$. To extend the transmission function beyond the digitized depth range, the decrease of the logarithm of the transmission with atmospheric depth is evaluated near the upper end of the available data. The initial lookup table is first extended to 1400 $\mathrm{g\,cm^{-2}}$ by linear extrapolation in $\log_{10}T$, from the deep-atmosphere trend of the digitized data. Then, for depths exceeding 1400 $\mathrm{g\,cm^{-2}}$, the model estimates a further energy-dependent slope utilizing the last four columns of the extended lookup table (1100, 1200, 1300, and 1400 $\mathrm{g\,cm^{-2}}$). For each neutron energy $E_i$, the local slope is estimated through a linear least-squares fit and given by
\begin{equation}
    m_i = \frac{d\log_{10} T(E_i,X)}{dX}.
\end{equation}
In the numerical implementation, the extrapolation is anchored at the last depth in the extended lookup table, $X_{\max}=1400\,\mathrm{g\,cm^{-2}}$, and is given by
\begin{equation}
    \log_{10} T(E_i,X) \simeq \log_{10} T(E_i,X_{\max})
    + m_i(X-X_{\max}) ,
\end{equation}
with $X > X_{\max}$. The integral $R(X)$ is precomputed up to a maximum slant atmospheric depth of $12{,}000\,\mathrm{g\,cm^{-2}}$. For larger slant atmospheric depths, we use the value of $R(X)$ at this upper limit.

%



%
%

\section*{Open Research Section}
SNOW version~1.0.0 \cite{solarNeutronModel}, used to generate the solar neutron response maps and rank neutron monitor stations, is publicly archived on Zenodo at \url{https://doi.org/10.5281/zenodo.25363420}.
The archive includes the source code, analysis and plotting scripts, historical-event parameters, digitized atmospheric transmission \cite{shibata1994}, NM64 response tables \cite{clem2000neutron}, and the 6NM64 yield values from Tables~A1--A3 of \citeA{artamonov2016neutron}. The SNOW source code is distributed under the MIT License and is also available on GitHub at \\ \url{https://github.com/LowEnergyAMS-UHM/SNOW}.

\section*{Conflict of Interest declaration}
The authors declare there are no conflicts of interest for this manuscript.

\acknowledgments
This work was supported by the National Science Foundation through ANSWERS Awards No.~2149809, No.~2149810, and No.~2149811; NASA Living With a Star under Award
No.~80NSSC20K1819; NASA under Award No.~80NSSC26K0529; and the U.S. Department of Energy under Award No.~DE-SC0025692.

%
%
\bibliography{agusample}

%
%
%
%
%

\end{document}